\documentclass[10pt,a4paper]{article}
\usepackage[utf8]{inputenc}
\usepackage{amsmath}
\usepackage{amsfonts}
\usepackage{amssymb}
\usepackage{graphicx}
\usepackage{graphics}
\usepackage{cite}
\usepackage{multirow}
\usepackage{subfig}
\usepackage{float}
\usepackage[toc,page]{appendix}
\usepackage{geometry}
\usepackage{authblk}
\usepackage{abstract}
\usepackage[colorlinks=true,citecolor=blue]{hyperref}
\title{Inflation in inverse $f(Q)$ gravity} 
\author[]{N. Malsawmtluangi \thanks{ Corresponding author, E-mail: \texttt{tei.naulak@gmail.com}}}
\affil[]{\small Department of Physics, Government Kolasib College\\ Kolasib-796081, Mizoram, India.}
\date{}

\newcommand\tst{\rule{0pt}{2.7ex}}
\newcommand\bst{\rule[-1.5ex]{0pt}{0pt}}
\newcommand{\tbs}{\tst\bst}

\begin{document}
\maketitle

\begin{abstract}
We investigate slow-roll inflation in $f(Q)$ gravity model of an inverse functional form $Q+M^4Q^{-n}$. We apply our obtained slow-roll parameters to the $\alpha$-attractor inflation models and find that this inverse $f(Q)$ model can make large $\alpha$ models more compatible with observational data. This model also predicts distinguishable departures from its General Relativity counterpart in the $n_s$ vs. $r$ plane especially in the $r$ sector. 
\end{abstract}

\section{Introduction}
The theory of General Relativity (GR) in which gravity manifests as curvature of spacetime implies absence of torsion and non-metricity. The theory has stood the test of time and passed several observational and experimental tests, although the theory is not without its own limitations \cite{exg}. In addition to modified and extended theories of GR \cite{exg, as1, as2, uep, ss1, ss2}, there are also equivalent theories of gravity such as the Teleparallel Equivalent of GR (TEGR) \cite{ft1, ft2} and the Symmetric Teleparallel Equivalent of GR (STEGR) \cite{jhs, cgr, ngr, tst,lh} where gravity is described by torsion and non-metricity respectively.

STEGR, where action is described by the non-metricity scalar $Q$, as an alternative to Einstein's GR has gained momentum in the past decade especially due to the novel perspective into the nature of gravity. While the theory yields dynamically equivalent results to GR in the linear scalar $Q$ form, the extension to functional forms of $Q$, that is, $f(Q)$, yields results that are no longer equivalent to GR's $f(R)$ \cite{trg1, trg2}.

$f(Q)$ gravity has been studied in the context of early- and late-time accelerated expansions of the universe, particularly the latter \cite{lt1, lt2, lt3, lt4, lt5, el1, el2, el3}. There are two different approaches to early-time accelerated expansion in $f(Q)$ gravity theory. While inflation can arise naturally without an assisting scalar field \cite{el1, el2, el3}, it can also be driven or assisted by a scalar field \cite{qif1, qif2, qif3}.

In this work, we study slow-roll inflation in STEGR where the model has an inverse functional form $f(Q)=Q+M^4Q^{-n}$, where $M$ has mass scale and $n$ is a positive number. This model has been introduced with $n=1$ case where it has been shown that this type of model can be relevant for dark energy applications \cite{cfg}. The model has also been investigated with CMB data, supporting the previous study \cite{inv}. Hence, we test the model's predictions on inflationary observables and compare them with those of GR. We also test the relevance of $n\geq 1$ case here.

While many inflation models have been ruled out by observational constraints \cite{pbk, cst1, cst2, cst3}, the $\alpha$-attractor models are still in good agreement with such constraints \cite{aat1, aat2, aat3}. The $\alpha$-attractor scenario features an almost flat potential ideal for the slow-roll condition. While there are two types of $\alpha$-attractor models, the $T$-model and the $E$-model, predictions of both models coincide at small $\alpha$ in the scalar spectral index $n_s$ versus the tensor-to-scalar ratio $r$ plane. Hence, the $T$-model is used in this study since it provides simpler potential form. Models with sufficiently small $\alpha$ at large number of e-folds $N$ converge towards the universal form,
\begin{equation}
    r\approx \frac{12\alpha}{N^2},~~n_s \approx 1-\frac{2}{N}
\end{equation}
and are consistent with observational data.

This paper is organized as follows. In section 2, we give a brief description of $f(Q)$ gravity up to the field equation. In section 3, we present inflation in the inverse $f(Q)$ model and obtain the slow-roll parameters in general. In section 4, we apply the parameters we have obtained in the previous section to the T-model of the $\alpha$-attractor models and compare our result with that of $\alpha$-attractor models in GR. We test our findings with Planck, BICEP/Keck 2018 (BK18) and BAO joint data which gives the constraint on tensor-to-scalar ratio as $r_{0.05}<0.035$ at $95\%$ confidence level (CL) \cite{pbk}. We report our conclusions in section 5.

\section{\texorpdfstring{$f(Q)$}{f(Q)} gravity}
In STEGR, the effects of gravity are embodied through the non-metricity tensor,
\begin{equation}
    Q_{\alpha \mu \nu}:=\nabla_\alpha g_{\mu \nu} \neq 0,
\end{equation}
which is symmetric in its final two indices, $Q_{\alpha \mu \nu}=Q_{\alpha \nu \mu}$. As a result, it has two independent traces:
\begin{eqnarray}
    Q_\alpha = g^{\mu \nu}Q_{\alpha \mu \nu},~~~\tilde{Q}^\alpha = g^{\mu \nu} Q_{\mu \nu \alpha}.
\end{eqnarray}
Action for STEGR with vanishing curvature and torsion can be expressed as,
\begin{equation}
S = \int_{\mathcal{M}} d^4x \sqrt{-g}\left[\frac{1}{2\kappa^2}f(Q)+\mathcal{L}_m(g)\right],
\end{equation}
where $\mathcal{M}$ indicates spacetime manifold, $\kappa^2=8\pi G$ and $\mathcal{L}_m$ is the standard matter term. $Q$ here is the non-metricity scalar expressed as,
\begin{eqnarray}
Q= \frac{1}{4}(Q_\alpha Q^\alpha -Q_{\alpha \beta \gamma}Q^{\alpha \beta \gamma})+\frac{1}{2}(Q_{\alpha \beta \gamma}Q^{\beta \alpha \gamma}-Q_\alpha \tilde{Q}^\alpha).
\end{eqnarray}
Varying the action with respect to the metric $g_{\mu \nu}$ using the identities
\begin{eqnarray}
T_{\mu \nu} &=& -\frac{2}{\sqrt{-g}}\frac{\delta (\sqrt{-g}\mathcal{L}_m)}{\delta g^{\mu \nu}}, \\
\delta g &=& -\frac{1}{2}\sqrt{-g}g_{\mu \nu} \delta g^{\mu \nu},
\end{eqnarray}
and assuming that the fields on the boundary go to zero, and then using the principle of least action $\delta_g S=0$, we get the field equation,
\begin{equation}\label{fe}
G_{\mu \nu} :=\frac{2}{\sqrt{-g}}\nabla_\alpha (\sqrt{-g}f_Q P^{\alpha}_{~\mu \nu})-\frac{1}{2}g_{\mu \nu}f(Q)+f_Q(P_{\mu \alpha \beta}Q_{\nu}^{~\alpha \beta} - 2Q^{\alpha \beta}_{~~\mu} P_{\alpha \beta \nu}) =\kappa^2 T_{\mu \nu},
\end{equation}
where $f_Q=\partial f/\partial Q$, and $P^\alpha_{~\mu \nu}$ is the non-metricity conjugate expressed as,
\begin{eqnarray}
    P^\alpha_{~\mu \nu}=-\frac{1}{4}( Q^\alpha_{~\mu \nu}-Q_{\mu~\nu}^{~\alpha}-Q_{\nu~\mu}^{~\alpha})+\frac{1}{4}g_{\mu \nu}(Q^\alpha-\tilde{Q}^\alpha)-\frac{1}{8}(\delta^\alpha_\mu Q_\nu +\delta^\alpha_\nu Q_\mu).
\end{eqnarray}
Varying the action with respect to the affine connection $\Gamma^\alpha_{~\mu \nu}$ yields
\begin{equation}
\nabla_\mu \nabla_\nu (\sqrt{-g}f_Q P^{\mu \nu}_{~~\alpha})=0,
\end{equation}
which is the connection field equation.

\section{Inflation in inverse \texorpdfstring{$f(Q)$}{f(Q)} model}
Let us assume a spatially flat universe described by the Friedmann-Lemaitre-Robertson-Walker (FLRW) metric,
\begin{equation}
ds^2 = -dt^2 + a^2(t)(dx^2+dy^2+dz^2).
\end{equation}
Using the metric tensor components $g_{\mu \nu}={\rm diag}(-1,a^2,a^2,a^2)$ and its determinant $\sqrt{-g}=a^3$, we can get the nonmetricity scalar $Q=6H^2$, where $H=\dot{a}/a$ is the Hubble parameter.

Evaluating the field equation \eqref{fe} for the
tt-component yields the Friedmann equations:
\begin{eqnarray}
&& 6H^2f_Q-\frac{1}{2}f(Q)=\kappa^2 \rho, \\
&&\dot{H}+3H^2 +\frac{\dot{f}_Q}{f_Q}H = \frac{1}{2f_Q}\left(\frac{1}{2}f(Q)-\kappa^2 p\right),
\end{eqnarray}
where $\kappa = 1/ m_{pl}$,$m_{pl}$ being the reduced Planck mass. These equations satisfy the continuity equation,
\begin{equation}
\dot{\rho}=-3H(p+\rho).
\end{equation}
Let us consider a class of $f(Q)$ model with inverse power of $Q$ given by
\begin{equation}
f(Q)=Q+\frac{M^4}{Q^n},
\end{equation}
where $n$ is a positive number and $M$ has the scale of mass \cite{cfg}. Hence, in this work, we use $M=10^{-2}~m_{pl}$. Here, $M=0$ corresponds to GR equivalent.

Then the Friedmann equations yield the energy density and pressure,
\begin{eqnarray}
\rho &=& \frac{6H^2}{2}-\frac{M^4}{(6H^2)^n}\left(n+\frac{1}{2}\right), \label{a1} \\
p &=& -3H^2-2\dot{H}+M^4(6H^2)^{-n}\left(n+\frac{1}{2}\right)-2\dot{H}nM^4(6H^2)^{-n-1}(2n+3).
\end{eqnarray}
Here, and from here onward, every calculation is done by taking the reduced Planck mass $m_{pl}=1$.

\subsection{Inflationary scenario}
The inflaton equation of motion in the FLRW metric is,
\begin{equation}
\ddot{\phi}+3H\dot{\phi}+V_{\phi}=0,
\end{equation}
where dot indicates derivative with respect to time $t$ and $V_\phi= dV/d \phi$. The energy density and pressure of the scalar field can be respectively written as,
\begin{eqnarray}
\rho &=& \frac{\dot{\phi}^2}{2}+V, \\
p &=& \frac{\dot{\phi}^2}{2}-V.
\end{eqnarray}
Considering the slow-roll condition, $V>>\dot{\phi}^2/2$, we can write $\rho \approx V$. Then, we can write eqn.\eqref{a1} as,
\begin{equation}
x = 2V + M^4 (2n+1)x^{-n},
\end{equation}
where we have put $x=6H^2$. Expanding $x$ as a power series in terms of $M^4(2n+1)$ around the root $2V$, the solution for the principal branch is,
\begin{equation}
x=2V+\sum_{k=1}^\infty \frac{(-1)^{k-1}}{k} \binom{(n+1)k-2}{k-1} \frac{M^{4k}(2n+1)^k}{(2V)^{(n+1)k-1}}.
\end{equation}
The series converges when the modulus of $M^4(2n+1)$ is sufficiently small. The higher orders of $k$ yield very small values, especially if $n>1$. Hence, taking upto only the first order of $k$ and putting back $x=6H^2$, we get,
\begin{equation}\label{a2}
H^2 = \frac{V}{3}+\frac{M^4(2n+1)}{6(2V)^n}.
\end{equation}
It can be seen from the above equation \eqref{a2} that the inverse $Q$ term introduces an additional contribution to the Hubble expansion rate. Then, we can get the first and second slow-roll parameters of the model as,
\begin{eqnarray}
\epsilon 
 &=& \frac{(V')^2}{2} \Big[V+\frac{(2n+1)M^4}{2(2V)^n}\Big]^{-2}\Big[1-\frac{n(2n+1)M^4}{(2V)^{n+1}}\Big]^2, \label{e1} \\
\eta 
 &=& \Big[\frac{V}{3}+\frac{(2n+1)M^4}{6(2V)^n}\Big]^{-1} \Big\{ \frac{V''}{3}\Big[1-\frac{n(2n+1)M^4}{(2V)^{n+1}}\Big]+\frac{(V')^2}{3 \label{e2}}\Big[\frac{n(n+1)(2n+1)M^4}{V(2V)^{n+1}}\Big]\Big\}-\epsilon.
\end{eqnarray}
Here, the slow-roll parameters depend on both the potential $V$ and its derivatives.

\begin{figure}
\centering
\includegraphics[scale=0.8]{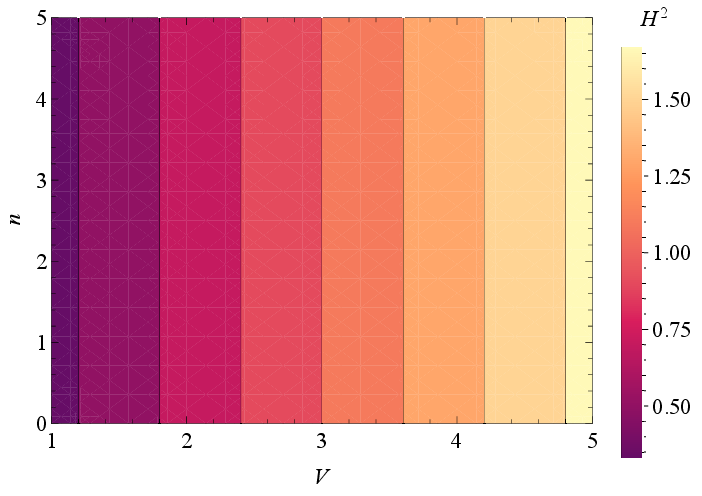}
\caption{Contour plot of $V$ vs $n$ to show variation of $H^2$.}
\label{f1}
\end{figure}
Upon plotting eqn.\eqref{a2}, we can see from figure \ref{f1} that the parameter $n$ is suppressed by the potential $V$. Thus any value of $n$ for any other variables $V$ and $H$ yields the same values. Hence, increasing the value of $n$, i.e., $n > 1$ does not yield relevantly different result from $n=1$.

\section{\texorpdfstring{$\alpha$}{alpha}-attractor model}
We examine the T-model of $\alpha$-attractors using the formulae we have obtained. 
The potential for the T-model is,
\begin{equation}
V=V_0 \tanh^2\left(\frac{\phi}{\sqrt{6\alpha}}\right),
\end{equation}
where $V_0$ is the height of the inflaton potential. Here, the parameter $\alpha$ determines the shape and width of the potential $V$. Since eqn.\eqref{a2} depends on $V$ and the slow-roll parameters depend on both $V$ and its derivatives, changing $\alpha$ consequently changes how strongly the $Q^{-n}$ term affects the inflationary observables.

Using eqns.\eqref{e1} and \eqref{e2}, we get the slow roll parameters:
\begin{eqnarray}
\epsilon &=& \Bigg\{0.33 V_0^2 \tanh ^2\left(\frac{0.408 \phi }{\sqrt{\alpha }}\right) \text{sech}^4\left(\frac{0.408 \phi }{\sqrt{\alpha }}\right) \left(1 -\frac{7.5\times 10^{-9} \coth ^4\left(\frac{0.408 \phi }{\sqrt{\alpha }}\right)}{V_0^2}\right)^2\Bigg\} \Bigg/ \nonumber \\
&& \Bigg\{\alpha  \left(V_0 \tanh ^2\left(\frac{0.408 \phi }{\sqrt{\alpha }}\right)+\frac{7.5\times 10^{-9} \coth ^2\left(\frac{0.408 \phi }{\sqrt{\alpha }}\right)}{V_0}\right)^2\Bigg\}, \label{e1a}
\end{eqnarray}

\begin{eqnarray}
\eta &=& -\Bigg\{0.33 V_0^2 \tanh ^2\left(\frac{0.408 \phi }{\sqrt{\alpha }}\right) \text{sech}^4\left(\frac{0.408 \phi }{\sqrt{\alpha }}\right) \left(1 -\frac{7.5\times 10^{-9} \coth ^4\left(\frac{0.408 \phi }{\sqrt{\alpha }}\right)}{V_0^2}\right)^2\Bigg\}\Bigg/ \nonumber \\
&& \Bigg\{\alpha  \left(V_0 \tanh ^2\left(\frac{0.408 \phi }{\sqrt{\alpha }}\right)+\frac{7.5\times 10^{-9} \coth ^2\left(\frac{0.408 \phi }{\sqrt{\alpha }}\right)}{V_0}\right)^2\Bigg\} \nonumber \\
&& +\Bigg\{0.11 V_0 \text{sech}^2\left(\frac{0.408 \phi }{\sqrt{\alpha }}\right) \left(1 -3. \tanh ^2\left(\frac{0.408 \phi }{\sqrt{\alpha }}\right)\right) \left(1 -\frac{7.5\times 10^{-9} \coth ^4\left(\frac{0.408 \phi }{\sqrt{\alpha }}\right)}{V_0^2}\right)\Bigg\} \Bigg/\nonumber \\
&& \Bigg\{\alpha  \left(0.33 V_0 \tanh ^2\left(\frac{0.408 \phi }{\sqrt{\alpha }}\right)+\frac{2.5\times 10^{-9} \coth ^2\left(\frac{0.408 \phi }{\sqrt{\alpha }}\right)}{V_0}\right)\Bigg\} \nonumber \\
&& +\Bigg\{3.33\times 10^{-9} \text{csch}^4\left(\frac{0.408 \phi }{\sqrt{\alpha }}\right)\Bigg\} \Bigg/ \nonumber \\
&& \Bigg\{\alpha  V_0 \left(0.33 V_0 \tanh ^2\left(\frac{0.408 \phi }{\sqrt{\alpha }}\right)+\frac{2.5\times 10^{-9} \coth ^2\left(\frac{0.408 \phi }{\sqrt{\alpha }}\right)}{V_0}\right)\Bigg\}. \label{e2a}
\end{eqnarray}
Using the end of slow roll condition, $\epsilon \approx 1$ in eqn.\eqref{e1a}, we obtain the value of $\phi_{end}$ and hence, $\phi$ using the relationship for the number of e-folds,
\begin{equation}
N = \frac{1}{m_{pl}^2}\int_{\phi_{end}}^{\phi} \frac{V(\phi)}{V'(\phi)}d\phi.
\end{equation}
Then, we subsequently get the slow-roll parameters as,
\begin{eqnarray}\label{sp1}
\epsilon &=& \Bigg\{0.33 V_0^2 \tanh ^2\Bigg(0.5 \cosh ^{-1}\Bigg(\frac{1.33 N}{\alpha }+1.35\Bigg)\Bigg) \text{sech}^4\Bigg(0.5 \cosh ^{-1}\Bigg(\frac{1.33 N}{\alpha }+1.35\Bigg)\Bigg)  \nonumber \\
&& \Bigg(1 -\frac{7.5\times 10^{-9} \coth ^4\Big(0.5 \cosh ^{-1}\Big(\frac{1.33 N}{\alpha }+1.35\Big)\Big)}{V_0^2}\Bigg)^2\Bigg\} \Bigg/ \nonumber \\
&& \Bigg\{\alpha  \Bigg(V_0 \tanh ^2\Bigg(0.5 \cosh ^{-1}\Bigg(\frac{1.33 N}{\alpha }+1.35\Bigg)\Bigg) \nonumber \\
&& +\frac{7.5\times 10^{-9} \coth ^2\Big(0.5 \cosh ^{-1}\Big(\frac{1.33 N}{\alpha }+1.35\Big)\Big)}{V_0}\Bigg)^2\Bigg\}.
\end{eqnarray}

\begin{eqnarray}\label{sp2}
\eta &=&-\Bigg\{0.33 V_0^2 \tanh ^2\Bigg(0.5 \cosh ^{-1}\Bigg(\frac{1.33 N}{\alpha }+1.35\Bigg)\Bigg) \text{sech}^4\Bigg(0.5 \cosh ^{-1}\Bigg(\frac{1.33 N}{\alpha }+1.35\Bigg)\Bigg) \nonumber\\
&& \Bigg(1 -\frac{7.5\times 10^{-9} \coth ^4\Big(0.5 \cosh ^{-1}\Big(\frac{1.33 N}{\alpha }+1.35\Big)\Big)}{V_0^2}\Bigg)^2\Bigg\} \Bigg/  \nonumber\\
&& \Bigg\{\alpha  \Bigg(V_0 \tanh ^2\Bigg(0.5 \cosh ^{-1}\Bigg(\frac{1.33 N}{\alpha }+1.35\Bigg)\Bigg)+
\frac{7.5\times 10^{-9} \coth ^2\Big(0.5 \cosh ^{-1}\Big(\frac{1.33 N}{\alpha }+1.35\Big)\Big)}{V_0}\Bigg)^2\Bigg\} \nonumber\\
&&+\Bigg\{0.11 V_0 \text{sech}^2\Bigg(0.5 \cosh ^{-1}\Bigg(\frac{1.33 N}{\alpha }+1.35\Bigg)\Bigg) \Bigg(1 -3 \tanh ^2\Bigg(0.5 \cosh ^{-1}\Bigg(\frac{1.33 N}{\alpha }+1.35\Bigg)\Bigg)\Bigg) \nonumber \\
&& \Bigg(1 -\frac{7.5\times 10^{-9} \coth ^4\Big(0.5 \cosh ^{-1}\Big(\frac{1.33 N}{\alpha }+1.35\Big)\Big)}{V_0^2}\Bigg)\Bigg\}
\Bigg/
\nonumber \\&& 
\Bigg\{\alpha  \Bigg(0.33 V_0 \tanh ^2\Bigg(0.5 \cosh ^{-1}\Bigg(\frac{1.33 N}{\alpha }+1.35\Bigg)\Bigg)+\frac{2.5\times 10^{-9} \coth ^2\Big(0.5 \cosh ^{-1}\Big(\frac{1.33 N}{\alpha }+1.35\Big)\Big)}{V_0}\Bigg)\Bigg\}
\nonumber \\
&& +\Bigg\{3.33\times 10^{-9} \text{csch}^4\Bigg(0.5 \cosh ^{-1}\Bigg(\frac{1.33 N}{\alpha }+1.35\Bigg)\Bigg)\Bigg\} \Bigg/ \nonumber \\
&&  \Bigg\{\alpha  V_0 \Bigg(0.33 V_0 \tanh ^2\Bigg(0.5 \cosh ^{-1}\Bigg(\frac{1.33 N}{\alpha }+1.35\Bigg)\Bigg)\nonumber \\
&& +\frac{2.5\times 10^{-9} \coth ^2\Big(0.5 \cosh ^{-1}\Big(\frac{1.33 N}{\alpha }+1.35\Big)\Big)}{V_0}\Bigg)\Bigg\}.
\end{eqnarray}
Using the relationships for the tensor-to-scalar ratio ($r$) and the scalar spectral index $n_s$,
\begin{eqnarray}
r&=& 16\epsilon, \\
n_s -1 &=& 2\eta - 6\epsilon,
\end{eqnarray}
and with eqns.\eqref{sp1} and \eqref{sp2}, we can obtain the values of $r$ and $n_s$ for various values of $\alpha$ and $N$.

\begin{figure}
\centering
\includegraphics[scale=0.8]{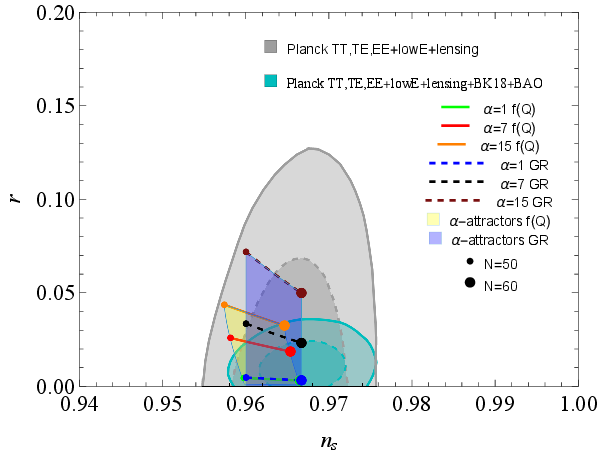}
\caption{Predictions of $\alpha$-attractor inflation models in $f(Q)=Q+M^4Q^{-n}$ for $n_s$ and $r$ at $k=0.002$ Mpc$^{-1}$ in comparison with those of GR. The plot shows $95\%$ (gray) and $68\%$ (dark gray) CL regions from Planck 2018, and $95\%$ (cyan) and $68\%$ (dark cyan) CL regions from Planck 2018 in combination with BK18+BAO data.}
\label{f2}
\end{figure}

\begin{table}[H]
\begin{center}
\begin{tabular}{c|c|c|c|c|c}
\hline
\multirow{2}{*}{$\alpha$} & \multirow{2}{*}{$N$}  & \multicolumn{1}{c}{$f(Q)$}  &&   \multicolumn{1}{c}{GR}   \tbs  \\ 
\cline{3-6}
 & & $n_s$ &  $r$ &  $n_s$ &  $r$ \tbs \\ 
\hline
\multirow{2}{*}{$\alpha=1$} & $50$ & $0.9597$ &   $0.0046$ & $0.96$ & $0.0048$ \tbs \\ 
 & $60$ & $0.9665$ &   $0.0032$ & $0.96667$  & $0.0033$ \tbs \\ 
\hline
\multirow{2}{*}{$\alpha=7$} & $50$ & $0.9581$ &   $0.026$ & $0.96$  & $0.0336$ \tbs \\ 
 & $60$ & $0.9653$ &   $0.0187$ & $0.96667$  & $0.0233$ \tbs \\ 
\hline
\multirow{2}{*}{$\alpha=15$} & $50$ & $0.9574$ &   $0.0437$ & $0.96$  & $0.072$ \tbs \\ 
 & $60$ & $0.9646$ &   $0.0326$ & $0.96667$ & $0.05$ \tbs \\ 
\hline

\end{tabular} 

\caption{Inflationary observables obtained for $\alpha$-attractor model with $f(Q)=Q+M^4Q^{-n}$. Results for GR $\alpha$-attractor models are shown for comparison.}
\label{table1}
\end{center}
 \end{table}
Figure \ref{f2} shows the inflationary predictions of the $\alpha$-attractor models in the inverse $f(Q)$ model and also in comparison with those of GR in the $n_s-r$ plane. The $f(Q)$ predictions are plotted in solid lines while the GR predictions are shown in dashed lines. The blue region indicates the predictions of GR while the yellow region indicates those of $f(Q)$. Here we consider three values of the parameter $\alpha$ namely $\alpha=1$, $\alpha=7$, $\alpha=15$ and the number of e-folds $N=50$ (small marker) and $N=60$ (large marker). Table \ref{table1} presents the numerical results corresponding to figure \ref{f2}. The gray and dark gray contours in the figure show Planck $95\%$ CL and $68\%$ CL regions respectively, while the cyan and dark cyan contour regions show the $95\%$ CL and $68\%$ CL regions respectively for the combination of Planck, BICEP/Keck 2018 and BAO data.

The predictions of the inverse $f(Q)$ model lie within the Planck $95\%$ CL region and considerably within the Planck+BK18+BAO $95\%$ region which suggests that the model can be compatible with the current CMB constraints. It can be seen that unlike in GR, $n_s$ and $r$ change considerably with increasing $\alpha$. At small $\alpha$, the predictions of inverse $f(Q)$ and GR are very close. This is because small $\alpha$-attractor models approach a universal inflationary regime. For the intermediate value $\alpha=7$, the difference in the predictions becomes more significant which becomes even more prominent as $\alpha$ further  increases due to the changing shape of the potential with $\alpha$ and its interaction with the $Q^{-n}$ term. The change in $r$ is considerable relative to that in $n_s$ which implies that the modification affects the tensor sector more strongly than the scalar spectral tilt in the parameter range studied.

\section{Conclusions}
In this work, we investigate slow-roll inflation in inverse $f(Q)$ gravity model of the form $Q+M^4Q^{-n}$, where $M$ has mass scale and $n$ is a positive number. We use a first-order expansion in $M^4$ to obtain the approximate Friedmann equation and to derive the slow-roll parameters. We also test the relevance of $n\geq 1$ and found that any value of $n$ yields the same values in the Hubble parameter and potential relationship, i.e., $n>1$ does not yield relevantly different result from $n=1$.

We study the inflationary predictions of the T-model of $\alpha$-attractors in the inverse $f(Q)$ gravity theory and compare our results with those of GR and with observational constraints from Planck and Bicep/Keck 2018 + BAO data. We find that the inverse $f(Q)$ model can potentially make large $\alpha$ models more compatible with observational constraints. The results demonstrate that the inverse $f(Q)$ model yields inflationary predictions compatible with observational constraints while exhibiting distinguishable departures from its GR counterpart which is especially visible in the tensor-to-scalar ratio sector.
 
The $\alpha$-attractor models provide a unified framework for describing the inflationary scenario. Since this study shows that the inverse $f(Q)$ gravity model can potentially make the $\alpha$-attractor models more compatible with empirical constraints, it will be interesting to further test this inverse $f(Q)$ model with other inflation models, especially those ruled out by current observational constraints, and test their compatibility with such constraints.
 
\section*{Acknowledgement}
NM is supported by funding from Anusandhan National Research Foundation (ANRF), New Delhi, India under Grant No. ANRF/IRG/2024/000836/PS.

\end{document}